\documentclass[pdflatex,sn-nature]{sn-jnl}
\usepackage{svg}
\usepackage{graphicx}%
\usepackage{multirow}%
\usepackage{amsmath,amssymb,amsfonts}%
\usepackage{amsthm}%
\usepackage{mathrsfs}%
\usepackage[title]{appendix}%
\usepackage{xcolor}%
\usepackage{textcomp}%
\usepackage{manyfoot}%
\usepackage{booktabs}%
\usepackage{algorithm}%
\usepackage{algorithmicx}%
\usepackage{algpseudocode}%
\usepackage{listings}%
\usepackage{hyperref}%
\usepackage[final]{changes} 
\hypersetup{
    colorlinks=true,
    citecolor=red,
    linkcolor=blue,
    urlcolor=blue
}

\begin{document}
\title[Article Title]{Vehicle-to-home discharging halves the impacts of electrification on United States distribution grids
}

\author[1]{\fnm{Priyadarshan} \sur{Priyadarshan}}\email{priyada@purdue.edu}

\author[1,2]{\fnm{Kevin J.} \sur{Kircher}}\email{kircher@purdue.edu}
\equalcont{Corresponding author}

\affil[1]{\orgdiv{School of Mechanical Engineering}, \orgname{Purdue University}, \orgaddress{\city{West Lafayette}, \state{IN}, \country{USA}}}
\affil[2]{\orgdiv{Elmore Family School of Electrical and Computer Engineering}, \orgname{Purdue University}, \orgaddress{\city{West Lafayette}, \state{IN}, \country{USA}}}

\abstract{Widespread adoption of electric vehicles and heat pumps can improve public health and climate outcomes but may strain the electricity distribution grid. Here, we investigate the potential of coordinated vehicle-to-home (V2H) discharging to mitigate grid impacts in electrified futures throughout the contiguous United States. We use device-level, hourly modeling of the residential and commercial sectors and private vehicles, accounting for county-by-county variation in the building and vehicle stocks. Without V2H, nationwide distribution grid reinforcement in an all-electric future costs utilities \replaced{\$437}{\$430} to \replaced{\$992}{\$980} billion, or \$3,300 to \replaced{\$7,600}{\$7,500} per household (95\% confidence intervals). Coordinated V2H could reduce these costs by 53\% (\$1,800 to \$4,000 per household). These savings are achievable with 50\% V2H adoption and ten days per vehicle per year of V2H  (nationwide averages), and with less battery degradation than uncoordinated, one-way charging. V2H can also run safety-critical loads during power outages, a potentially life-saving resilience benefit. Relative to V2H, enabling vehicle-to-grid discharging requires additional permitting and electrical work but provides negligible additional reduction in grid-reinforcement costs.}


\maketitle

In the United States, 100,000 to 200,000 premature deaths per year are attributed to air pollution from burning fossil fuels \cite{vohra2021global, lelieveld2023air}. Fossil-fueled transportation and heating also emit approximately half of United States greenhouse gas pollution \cite{USEPA2023}. Transitioning to electric vehicles (EVs) and electric heating can improve public health and climate outcomes \cite{peters2020public, chen2025vehicle}, but also increases electricity demand, potentially straining aging power grid infrastructure.

In most United States power systems, air conditioning on the hottest days currently drives peak electricity demand. However, increased adoption of electric heating will likely shift peak demand to winter and substantially increase demand peaks \cite{mai2018electrification,tarroja2018translating,amonkar2023differential,buonocore2022inefficient,bistline2021deep}. EVs could further exacerbate demand peaks in winter, when EVs use more energy for cabin heating and battery thermal management \cite{ssembatya2024dual,protopapadaki2017heat}. These challenges could raise peak electricity demand beyond infrastructure capacities, causing power quality issues or blackouts \cite{damianakis2023assessing,priyadarshan2024edgie}. To mitigate these risks, utilities typically invest in new electrical infrastructure, including poles, wires, and transformers, and pass the costs through to ratepayers by raising electricity prices \cite{larsen2018projecting,fant2020climate}. Higher electricity prices could weaken economic incentives for further electrification, making electrification a self-limiting process. Here, we investigate the potential of coordinated EV charging and discharging to mitigate this feedback effect.

Several lines of research have investigated the impacts of electrification on United States power grids. For high-voltage transmission systems, one study found that 90\% adoption of EVs and 70\% adoption of heat pumps (efficient electric heating and cooling machines) could increase peak nationwide demand by 38\% \cite{mai2018electrification, murphy2021electrification, steinberg2017electrification}. A New England study found that 30\% EV adoption and 100\% heat pump adoption could increase peak demand by 235\% \cite{Specian2021}, primarily due to high, coincident heat demand on the coldest winter nights, when air-source heat pump efficiencies are lowest. For medium-voltage distribution systems, two California studies found that 67\% of feeders are at risk under 100\% EV adoption \cite{li2024impact}, and that grid reinforcement could cost \$1 to \$10 billion  (\$200 to \$2,000 per household) \cite{elmallah2022can}.  Priyadarshan et al. \cite{Priyadarshan2025} estimated that with 100\% electrification of private vehicles, space heating, and water heating, nationwide residential distribution grid reinforcement could cost \$350 to \$790 billion (\$2,800 to \$6,400 per household). On average over the three coldest United States climate zones, future all-electric peak demand in \cite{Priyadarshan2025} was three times higher than today's peak demand. The dominant driver of annual peak demand in all-electric futures varied by climate: In Miami (hot and humid), EV charging constituted 60\% of the peak, but in Minneapolis (very cold), space heating constituted 90\% of the peak.

Fewer studies have investigated strategies for mitigating the impacts of electrification on power grids. At the national scale, Priyadarshan et al. \cite{Priyadarshan2025} estimated that coordinating EV charging but not discharging---referred to here as one-way EV coordination---alongside smart thermostats for space heating, air conditioning, and water heating could reduce distribution grid reinforcement costs by 43\%. At the regional scale, Owens et al. \cite{owens2022can} found that in New England with 5\% to 80\% EV adoption, coordinating EV charging and discharging---referred to here as two-way EV coordination---could save \$0.2 to \$1.3 billion (\$30 to \$210 per household) in combined buildout of generation, transmission, and distribution infrastructure. Zhang et al. \cite{zhang2020quantifying} estimated that with 10\% EV adoption, two-way EV coordination could reduce peak demand in the Midwest transmission grid by 18\%.

\begin{figure}
    \centering
    \includegraphics[width=\linewidth]{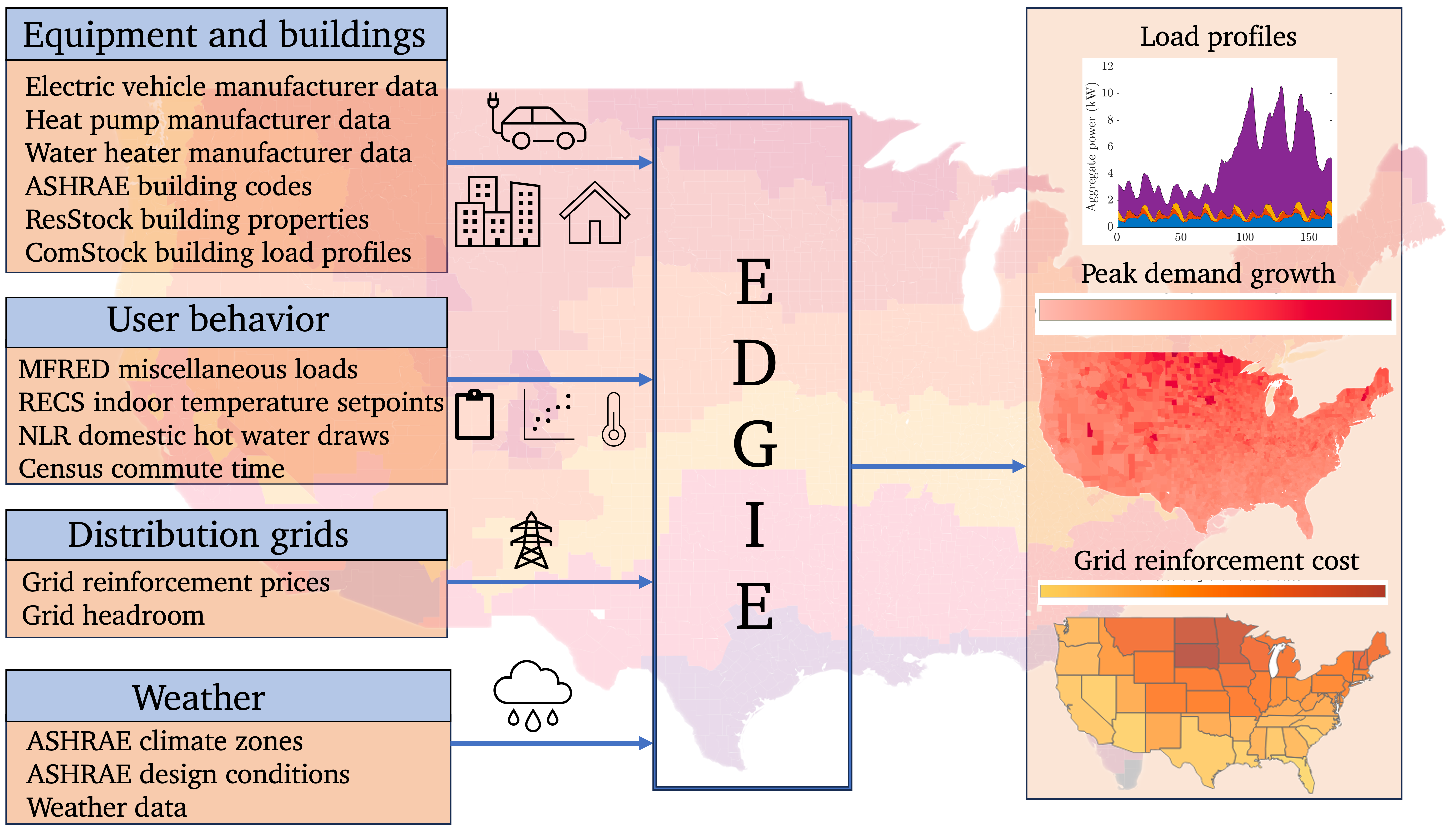}
    \caption{Model information flow. EDGIE (Emulating the Distribution Grid Impacts of Electrification), an empirically validated, multi-physics simulation tool, uses county-level data on vehicles and buildings to generate hourly, device-level load profiles and distribution grid reinforcement statistics throughout the contiguous United Sates. The methods section discusses the input data sources. SI section 1 summarizes the modeling approach.} 
    \label{fig:Overview}
\end{figure}

This paper is the first to study the potential of two-way EV coordination to mitigate the impacts of electrification on distribution grids throughout the contiguous United States. Using a newly developed version of the EDGIE toolbox \cite{priyadarshan2024edgie, Priyadarshan2025}, we model county-specific housing characteristics, driving patterns, and weather. We simulate three million housing units and six million EVs under 100\% electrification of the residential and commercial sectors and private vehicles. (Section 5.5 of the Supplementary Information [SI] document considers intermediate electrification adoption rates.) We analyze one-way EV coordination and two configurations of two-way EV coordination: Vehicle-to-home (V2H, in which an EV can discharge stored energy to power loads within a residential building) and vehicle-to-grid (V2G, in which an EV can power loads within a building or export energy beyond the building to the broader distribution grid). Both V2H and V2G enable safety-critical loads---such as medical devices or heating and cooling equipment---to run during blackouts. V2H and V2G can also alleviate strain on electrical infrastructure during non-blackout conditions by shifting loads from the grid to the EV battery. Compared to V2H, V2G generally requires more regulatory approvals and more complex electrical work.

To the authors' knowledge, the new EDGIE version has the highest spatial resolution and data fidelity of any software tool for United States EV modeling. Chen et al. developed the nearest modeling tool of which we are aware for a high-resolution, nationwide study \cite {chen2025vehicle}. Chen et al. investigated a different problem from the one studied here: Using two-way EV coordination to reduce greenhouse gas emissions and electricity costs. They highlighted that aside from \cite{Priyadarshan2025}, existing work on one- and two-way EV coordination is limited to a small number of cities \cite{garcia2022feasibility, tahir2024strategic, ouramdane2022home, zafar2022pv}, and often omits heterogeneity in vehicle types, driving patterns, and housing characteristics. Prior papers that did consider such heterogeneity evaluated it for a single building archetype and location \cite{chen2024impact, patankar2024vehicle, santos2025business, higashitani2021evaluation}. Chen et al., by contrast, used data from the National Household Travel Survey \cite{nhts2017} and ResStock \cite{Resstock} to simulate 15 mid-size EVs and one location-specific single-family detached house in each of 432 regions. Chen et al. found that two-way EV coordination could reduce greenhouse gas emissions in 69\% of counties. For all-electric houses with hourly electricity prices, two-way EV coordination could reduce charging costs by \$220 to \$400 per vehicle per year relative to uncoordinated charging. Relative to Chen et al. \cite{chen2025vehicle}, we extend the model breadth and fidelity by enhancing the spatial resolution from 432 regions to 3,090 counties, by including location-specific vehicle types, by considering attached housing (such as apartments and row houses) as well as detached single-family houses, and by considering the commercial sector (such as office, hospitality, healthcare, education, and retail buildings). We include large apartment complexes, which are sometimes categorized as commercial buildings, in the residential sector. We also tune driving patterns to census data and validate EDGIE updates against the National Household Travel Survey (discussed in SI section 4).

This paper finds that with 100\% electrification and no EV coordination or other demand-side management, nearly all United States counties require distribution grid reinforcement. The anticipated costs to distribution utilities are \replaced{\$437}{\$430} to \replaced{\$992}{\$980} billion, including \replaced{\$284}{\$280} to \replaced{\$645}{\$635} billion to accommodate residential electrification and \replaced{\$153}{\$151} to \replaced{\$347}{\$342} billion to accommodate commercial electrification. One-way EV coordination and coordinated V2H reduce distribution grid reinforcement costs by \replaced{11\%}{12\%} and 53\%, respectively. Relative to V2H, V2G negligibly reduces grid reinforcement costs. On average nationwide, cost savings from V2H are achievable with 50\% of households installing V2H (discussed in SI section 5.2), ten days per vehicle per year of V2H, and less battery degradation than uncoordinated EV charging. We estimate that in an all-electric future with coordinated V2H, each V2H-capable EV avoids \$2,100 to \$4,900 in distribution grid reinforcement costs. These social benefits complement the household-level resilience benefits of running safety-critical loads from V2H during power outages.

This paper could be useful for distribution utilities, state utility regulators, electrification program designers, or EV makers. Utilities and regulators might consider V2H as an alternative or supplement to installing new power lines or transformers, using the spatially-resolved cost estimates in this paper to guide comparisons. Given the perhaps surprising potential of V2H to reduce distribution grid reinforcement costs, as well as the resilience value of running critical loads from V2H during power outages, electrification program designers might consider subsidizing V2H installation or conditioning certain EV incentives on V2H capabilities. Similarly, this paper's demonstration of the economic and resilience value of V2H might encourage EV makers to expand their V2H offerings and streamline V2H setup.

\section*{Results}\label{sec2}

\subsection*{V2H reduces demand peaks}\label{sec:impact}

We simulate peak heating and cooling weeks in each county under (1) a business-as-usual scenario that models today's building and vehicle stocks, and (2) an all-electric scenario that models 100\% electrification of residential buildings, commercial buildings, and private vehicles. SI section 5.5 considers intermediate electrification rates. In the all-electric scenario, all housing uses air-to-air heat pumps for space heating and air conditioning, as well as electric resistance backup heat when demand exceeds heat pump capacity. Heat pumps in cold climates meet the United States Department of Energy’s Cold Climate Heat Pump Challenge specifications \cite{doe2024cold}. All housing uses heat-pump water heaters. For commercial buildings, we use data from a ComStock \cite{NREL_ComStock_Datasets} scenario with a mix of central air-to-water heat pumps and air-to-air heat pump rooftop units.

\begin{figure}
    \centering
    \includegraphics[
    width=\linewidth, ]{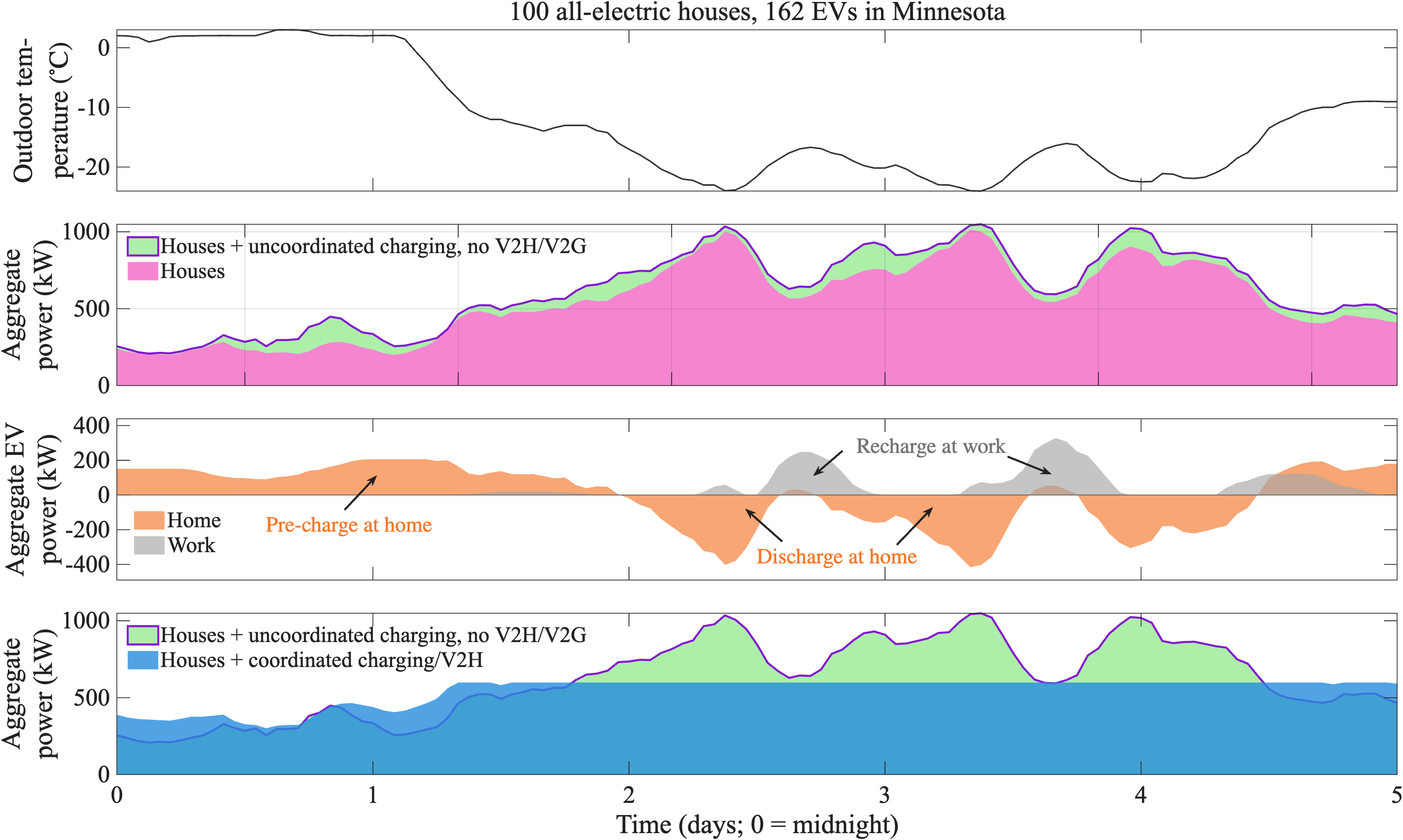}
    \caption{Peak shaving with V2H. Top: Outdoor air temperature over five cold days in Minnesota. Second plot: Aggregate power demand from the non-EV loads (pink) in 100 all-electric houses and from uncoordinated, one-way charging (green) of 162 EVs with heterogeneous charging profiles. Without V2H, demand peaks when the outdoor temperature is lowest. Third plot: Aggregate power from coordinated EV charging (positive) and discharging (negative) at home (orange) and work (gray). The EVs pre-charge on the first and second days in anticipation of demand peaks on the third, fourth, and fifth days, during which the EVs discharge at home. The EVs also recharge at work on the third and fourth days, bringing energy home to enable more V2H, a strategy we refer to as spatial arbitrage. Bottom: Coordinated V2H reduces peak aggregate demand (blue) by 42\%.}
    \label{fig:v2hExample}
\end{figure}

\begin{figure}
    \centering
    \includegraphics[width=\linewidth]{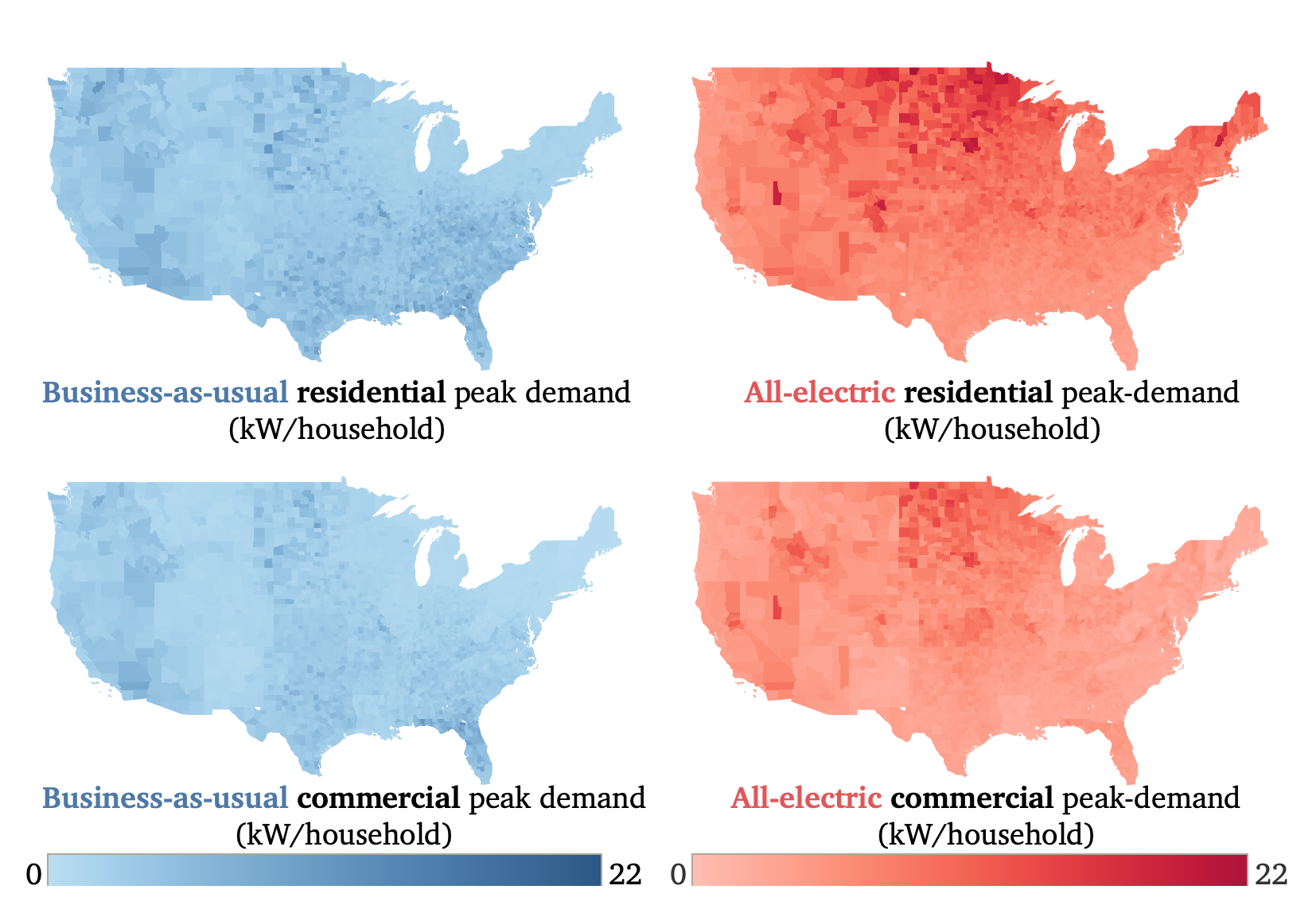}
    \caption{Demand peaks before and after electrification. Top/bottom: Residential/commercial sectors. Under business as usual (left), demand peaks are high in hot areas and in cold rural areas with significant electric heating. In an all-electric future with uncoordinated EV charging and no V2H (right), peaks increase and shift to colder areas. We estimate the annual demand peak in each county by simulating a peak heating week and a peak cooling week.}
    \label{fig:heatmaps}
\end{figure}

We simulate EV coordination using deterministic convex optimization with perfect forecasts of future driving behavior. The objectives are to reduce peak residential and commercial demand, total energy use, and switches between EV charging modes. We balance these competing objectives using a scalarization approach that monetizes each objective and minimizes their sum. The Methods section and SI section 2 discuss the optimization formulation in more detail.

Figure \ref{fig:v2hExample} illustrates coordinated V2H for 100 all-electric houses and 162 EVs with heterogeneous charging patterns during five cold days in Minnesota. The top plot shows the outdoor temperature. The second plot shows the aggregate power demand (pink area) of all household loads other than EV charging, as well as the aggregate EV power demand (green area) with uncoordinated charging and no V2H. Total electricity demand (purple curve) peaks due to space heating when the outdoor temperature (top plot) plummets on the third and fourth days. In the third plot, EVs pre-charge at home (orange area above zero) on the first and second days, anticipating demand peaks, then discharge at home (orange area below zero) during peak hours. We refer to this strategy as {\it temporal arbitrage:} Shifting load by charging and discharging at the same location but different times. EVs also recharge at work (gray area) on the third and fourth days, bringing energy home to enable more V2H. We refer to this strategy as {\it spatial arbitrage:} Shifting load by charging at one location and discharging at another. In the bottom plot, reshaped demand (blue area) with coordinated V2H peaks at 42\% below the peak aggregate demand without EV coordination (purple curve). Although charging at work adds demand in the commercial sector, the peak commercial demand with coordinated V2H does not exceed the original peak with uncoordinated charging (SI Figure \replaced{S22}{S19}).

Figure \ref{fig:heatmaps} shows heatmaps of the annual peak demand without EV coordination in each county, normalized by the number of households, for the residential (top) and commercial (bottom) sectors under the business-as-usual (left) and all-electric (right) scenarios. Under business as usual, demand peaks are highest at 13 kW per household in the hottest regions, such as the Southeast and Southwest, driven by air conditioning, and in cold rural areas, driven by electric heating. In the all-electric scenario, demand peaks are highest at 22 kW per household in the coldest regions, such as the northern Midwest, driven by space heating with heat pumps and backup electric resistance. For reference, SI Figure \replaced{S20}{S17} shows a heatmap of the current rates of fossil-fueled heating in each county.

\begin{figure}
    \centering
    \includegraphics[width=\linewidth]{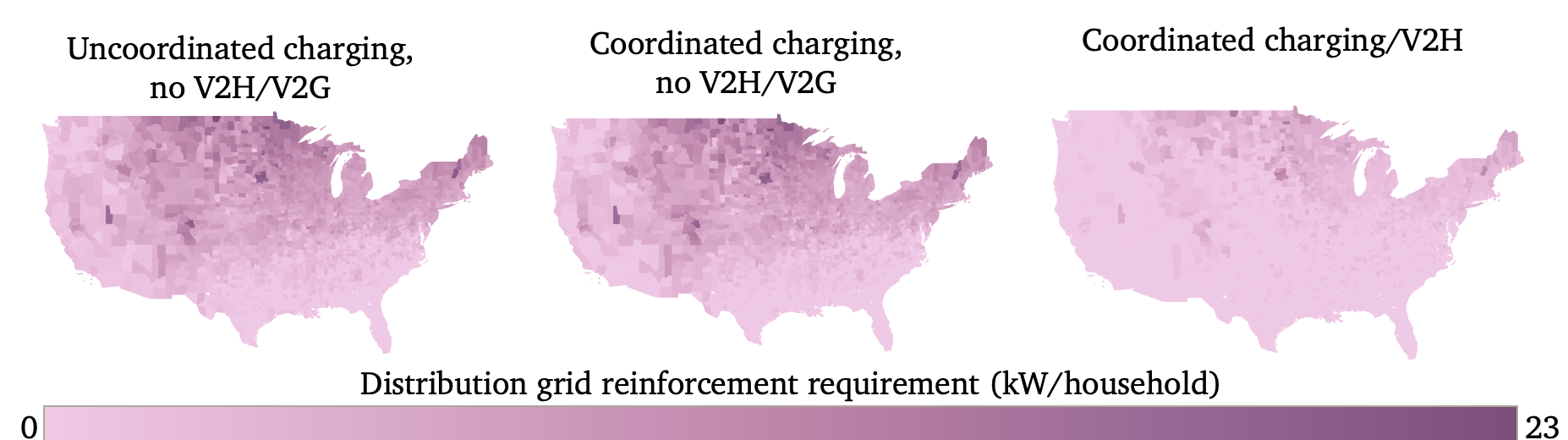}
    \caption{Residential distribution grid reinforcement requirements in all-electric futures. With no EV coordination (left), requirements are highest in the Rocky Mountains, northern Midwest, and Northeast. Coordinated EV charging (middle) reduces requirements noticeably in mild climates. Coordinated EV charging/V2H (right) reduces requirements significantly in all climates. SI Figure \replaced{S18}{S15} shows the differences between these heatmaps (left minus center and left minus right).}
    \label{fig:strategies}
\end{figure}

We estimate the distribution grid reinforcement requirement as the difference between the all-electric and business-as-usual distribution grid capacities. In each county, we simulate 1,000 housing units and corresponding sets of vehicles and commercial buildings, rescale the aggregate residential and commercial demands based on population, then add safety margins to model headroom between today's demand peaks and distribution grid capacities. As in \cite{Priyadarshan2025}, we vary the headroom in business-as-usual distribution grids between 15\% and 36\% based on hosting capacity analyses by seven utilities in New York State \cite{Takahashi2024}. In the all-electric scenario, we set the headroom to 20\% in all counties. This aligns with the National Electrical Code recommendation of 25\% oversizing (or, equivalently, 20\% headroom) for circuit breaker panels \cite{golino2024let, Walker2024AffordableElectrification}. In practice, utilities typically size distribution components based on internal design protocols that are not publicly available \cite{davis2024sizing}. SI section 5.4 analyzes the sensitivity of the nationwide distribution grid reinforcement cost to headroom assumptions.

Figure \ref{fig:strategies} shows the estimated distribution grid reinforcement requirement in each county's residential sector, normalized by the number of households. With uncoordinated charging and no V2H or V2G (left), grid reinforcement requirements are higher in the northern Midwest, Northeast, and Rocky Mountain regions due to higher space heating demand. Some southern states also require grid reinforcement, mainly due to uncoordinated EV charging. To evaluate how EV coordination alters the impacts of electrification on distribution grids, we apply the optimization approach illustrated in Figure \ref{fig:v2hExample} at large scale in each county. One-way EV coordination (middle) significantly reduces grid reinforcement requirements in mild climates but has less relative impact in the north. However, V2H (right) substantially reduces grid reinforcement requirements everywhere.

\subsection*{V2H halves distribution grid reinforcement costs}\label{sec:cost}

\begin{figure}
    \centering
    \includegraphics[width=\linewidth]{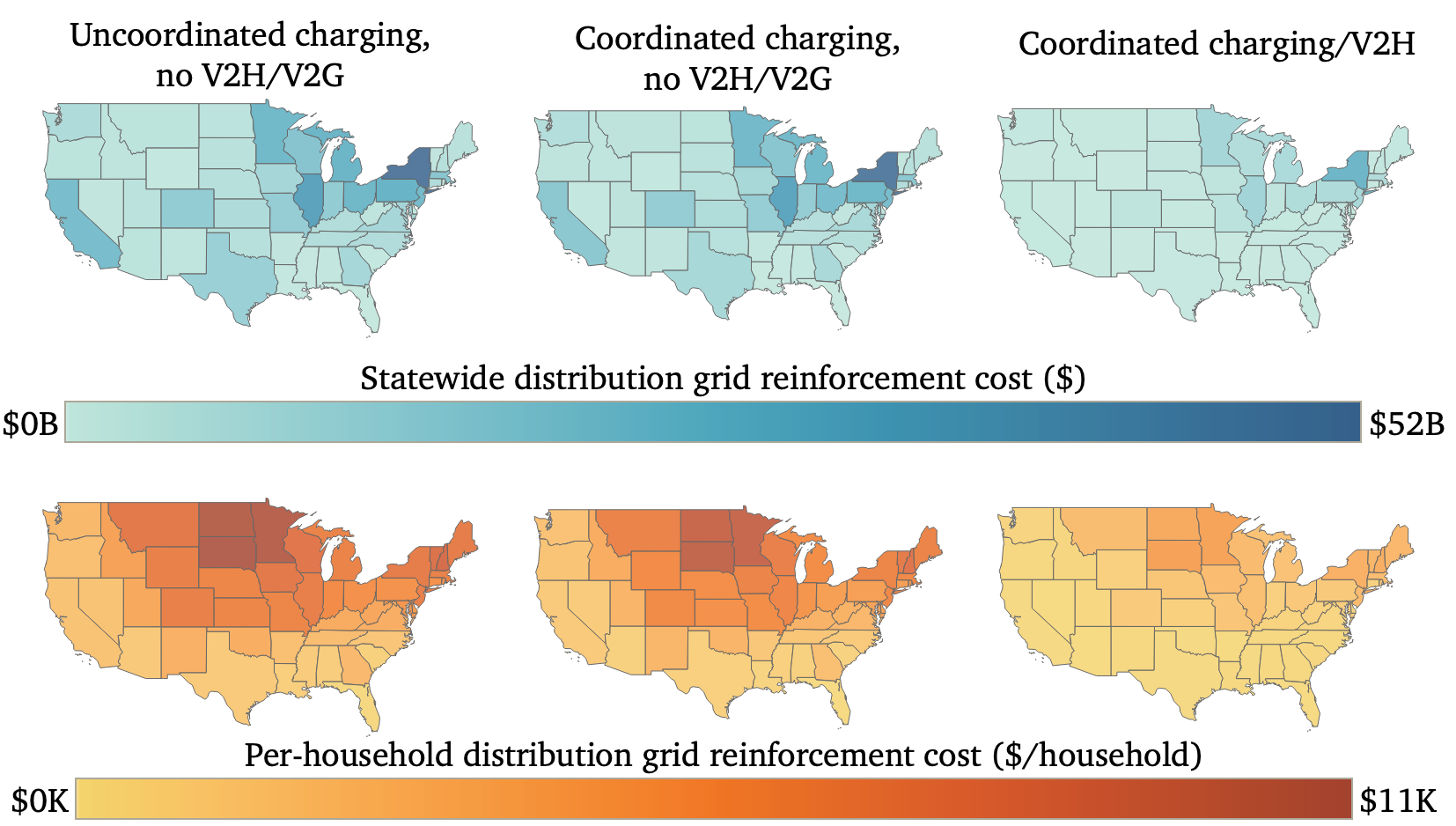}
    \caption{Distribution grid reinforcement costs for the residential sector with the mean distribution grid reinforcement price. Without EV coordination (left), per-household costs (bottom) are highest in cold states, while statewide costs (top) also increase with population (SI Figure \replaced{S21}{S18}). One-way EV coordination (middle) reduces costs modestly. V2H (right) cuts costs roughly in half. SI Figure \replaced{S18}{S15} shows the differences between these heatmaps (left minus center and left minus right).}
    \label{fig:statewideCost}
\end{figure}

The previous section estimated the physical distribution grid reinforcement requirement in each county. This section estimates the associated cost as the product of the distribution grid reinforcement requirement (in kW) and a \$/kW price. We estimate a national price using the methods in the `Distribution grid reinforcement costs' section of \cite{Priyadarshan2025}, which produce a mean price of 960 \$/kW and a 95\% confidence interval of 587 to 1,331 \$/kW. We then scale the nationwide price by a county-specific factor to account for spatial variation in relevant labor costs (SI section 5.3). This yields a county-specific price that models both the one-time capital costs of reinforcing infrastructure and the increased annual costs associated with operating and maintaining a larger grid. It includes costs incurred at primary components, such as substation transformers and high-capacity feeders, as well as secondary components, such as final line transformers and lower-capacity lines. This price does not model electrical infrastructure costs typically paid by individual households, such as replacing circuit breaker panels or wiring within buildings \cite{pergantis2025protecting}.

Figure \ref{fig:statewideCost} shows heatmaps of residential distribution grid reinforcement costs with the mean grid reinforcement price. Statewide costs (top) are highest in states such as New York that have high populations and cold winters. With no EV coordination (top left), New York requires \replaced{\$52}{\$50} billion in distribution grid reinforcement. One-way EV coordination (top middle) and coordinated V2H (top right) reduce the New York cost by \$2 and \$26 billion (4\% and 54\%), respectively. Normalizing costs by the number of households removes the effects of population density. Per-household costs (bottom) are highest in states such as Minnesota that have the coldest winters. With no EV coordination (bottom left), Minnesota requires \$11,000 per household in distribution grid reinforcement. One-way EV coordination (bottom middle) and coordinated V2H (bottom right) reduce the Minnesota cost per household by \$1,000 and \$7,000 (9\% and 64\%), respectively. Figure \ref{fig:statewideCost} compares costs in the 100\% electrification scenario with varying EV coordination configurations; SI section 5.5 presents cost comparisons at intermediate electrification rates.

One-way EV coordination has a relatively small impact on residential distribution grid reinforcement costs because uncoordinated EV charging demand has little overlap with summer or winter peaks. Summer peaks, driven by air conditioning, typically occur in the late afternoon or early evening, when many EVs are not at home. Winter peaks, driven by space heating, typically occur in the early morning, by which time most EVs have finished overnight charging. V2H, however, is particularly effective at reducing winter peaks because most EVs are at home and available to power heat pumps during early-morning heating peaks.

\begin{figure}
    \centering
    \includegraphics[height=0.45\textheight]{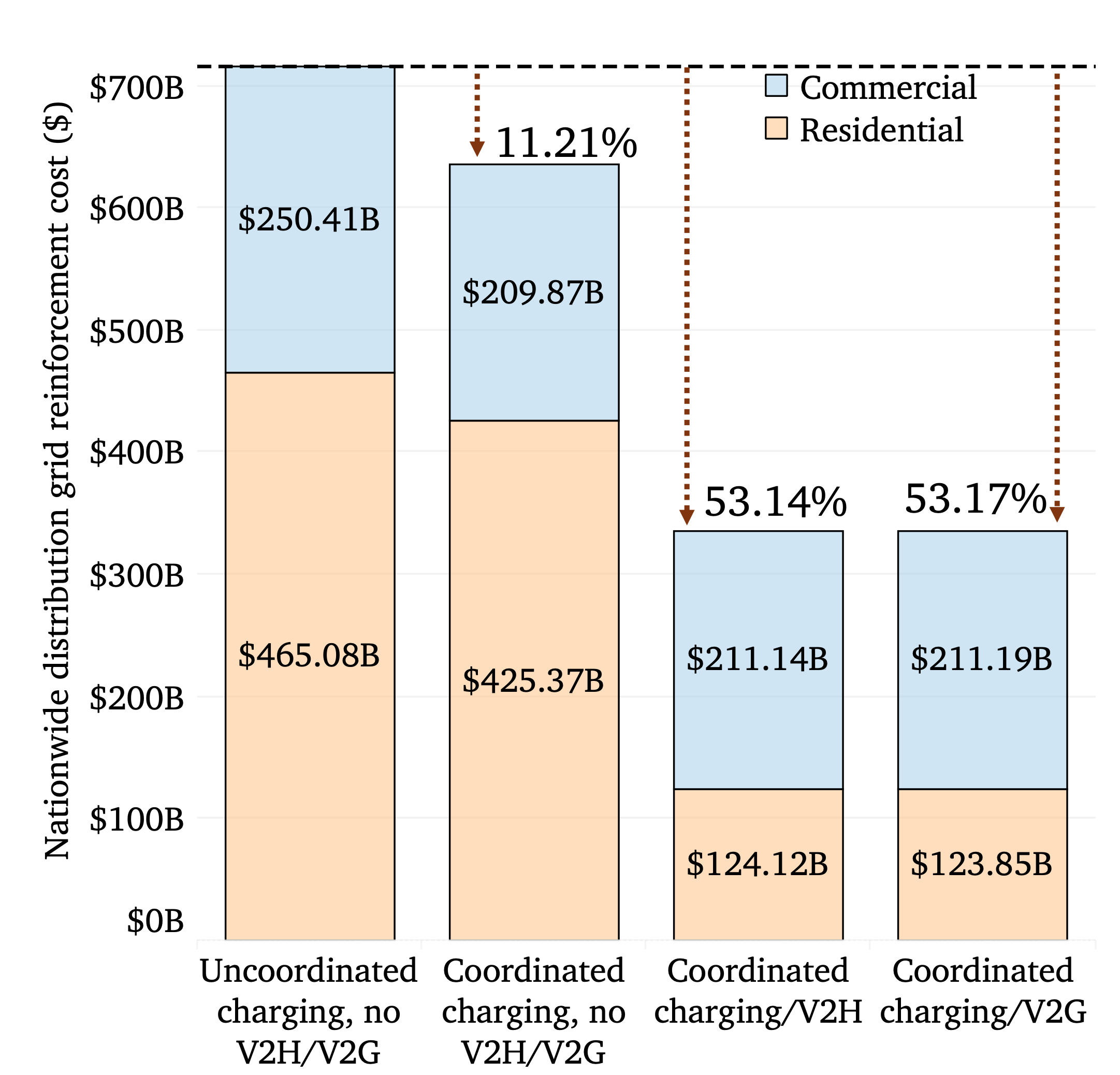}
    \caption{Nationwide distribution grid reinforcement cost reductions from EV coordination. Coordinated charging (middle left) and V2H (middle right) reduce nationwide costs by \replaced{11\%}{11.7\%} and \replaced{53\%}{53.5\%}, respectively. Relative to V2H, V2G (far right) reduces costs by an \replaced{absolute difference of}{additional} \replaced{0.03}{0.04\%}\added{percentage points}.}
    \label{fig:barplot}
\end{figure}

In aggregate over the contiguous United States, distribution grid reinforcement to accommodate full electrification with no EV coordination, V2H/V2G, or other demand-side management costs \replaced{\$284}{\$280} to \replaced{\$645}{\$635} billion (95\% confidence interval with respect to the grid reinforcement price) for the residential sector and \replaced{\$153}{\$151} to \replaced{\$347}{\$342} billion for the commercial sector. Including both sectors, the nationwide cost is \replaced{\$437}{\$430} to \replaced{\$992}{\$980} billion, or \$3,300 to \replaced{\$7,600}{\$7,500} per household.

Figure \ref{fig:barplot} shows nationwide distribution grid reinforcement costs for the residential and commercial sectors at the mean grid reinforcement price. Without EV coordination (far left), distribution grid reinforcement to accommodate full electrification costs \replaced{\$715}{\$705} billion nationwide (65\% residential, 35\% commercial). One-way EV coordination (middle left) decreases the residential and commercial costs by \replaced{\$40}{\$42} and \$41 billion (9\% and 16\%), respectively, and the nationwide cost by \replaced{\$81}{\$82} billion (11\%). Relative to the `one-way EV coordination' scenario, coordinated V2H (middle right) decreases the residential cost by \replaced{\$301}{\$296} billion (71\%) and increases the commercial cost by \replaced{\$1.3}{\$1.4} billion (0.6\%), decreasing the nationwide cost by \replaced{\$299}{\$295} billion (47\%). The \replaced{\$1.3}{\$1.4} billion commercial cost increase relative to `one-way EV coordination' is due to spatial arbitrage: EVs charging at work to bring energy home for V2H. (SI Figure \replaced{S19}{S16} shows the commercial distribution grid reinforcement requirements under all scenarios.) Relative to the `no EV coordination' scenario, coordinated V2H decreases the residential, commercial, and nationwide costs by \replaced{\$341}{\$338}, \$39, and \replaced{\$380}{\$377} billion (74\%, 16\%, and 53\%), respectively. Moving from V2H to V2G (far right) decreases the residential, commercial, and nationwide costs by \$0.2, \replaced{$-$\$0.05}{\$0.05}, and \replaced{\$0.22}{\$0.32} billion (0.2\%, \replaced{0.00\%}{0.02\%}, and \replaced{0.06\%}{0.01\%}), respectively.

\subsection*{A little V2H goes a long way}\label{sec3}

\begin{figure}
    \centering
    \includegraphics[ width=\linewidth]{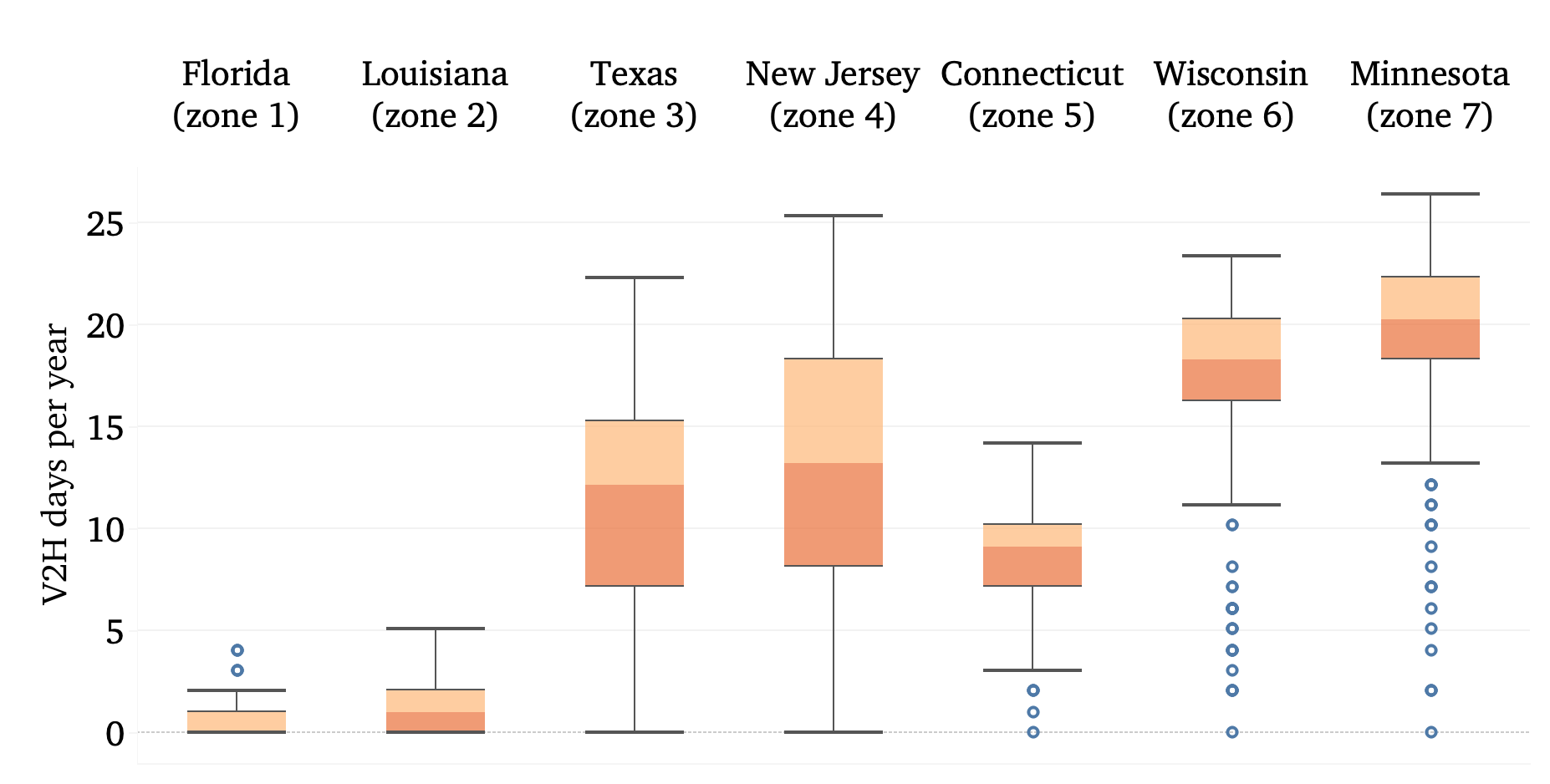}
    \caption{Distributions over vehicles of the number of V2H days per year. Columns: Hottest (left) to coldest (right) climates. Orange box: Interquartile range (25th to 75th percentile). Within each box, the median separates the light and dark orange regions. Whiskers (black lines) extend from the box to the farthest data points within 1.5 times the interquartile range of the box. Blue circles: Outliers. }
    \label{fig:v2hdays}
\end{figure}

Frequent use of V2H could require charging more often, potentially inconveniencing drivers or accelerating battery degradation \cite{chen2025vehicle, darcovich2017effect}. This section investigates how often V2H is required to mitigate distribution grid reinforcement and how this affects battery degradation. We investigate these effects by simulating 100 housing units and the associated EVs and commercial buildings in one representative location per climate zone. We simulate for one year with hourly time steps in the all-electric scenario with no EV coordination and with coordinated V2H. We estimate the loss of each battery's energy capacity after 20 years of operation under each charging pattern and local outdoor temperature profile. SI section 3 discusses the battery degradation model, its limitations, and how we select a representative location for each climate zone.

Figure \ref{fig:v2hdays} shows box plots of the number of days per vehicle per year that V2H is used at least once in the hottest climate (zone one, left) through the coldest climate (zone seven, right). V2H is generally needed less often in warmer climates. In zones one through five, the median (over vehicles) numbers of V2H days per year range from zero to 13 (0\% to 3.5\% of days). However, in the two coldest climates---zones six and seven---the median numbers of V2H days per year are 18 and 20 (4.9\% and 5.5\% of days), respectively. The worst-case (over vehicles) number of V2H days per year ranges from four in zone one to 27 in zone seven. The nationwide weighted average number of V2H days per year, weighted by the number of vehicles in each climate zone, is 10 (2.7\% of days). We calculate this nationwide average by first calculating the mean number of V2H days per vehicle per year for each climate zone, then taking the population-weighted average over climate zones.

\begin{figure}
    \centering
    \includegraphics[ width=\linewidth]{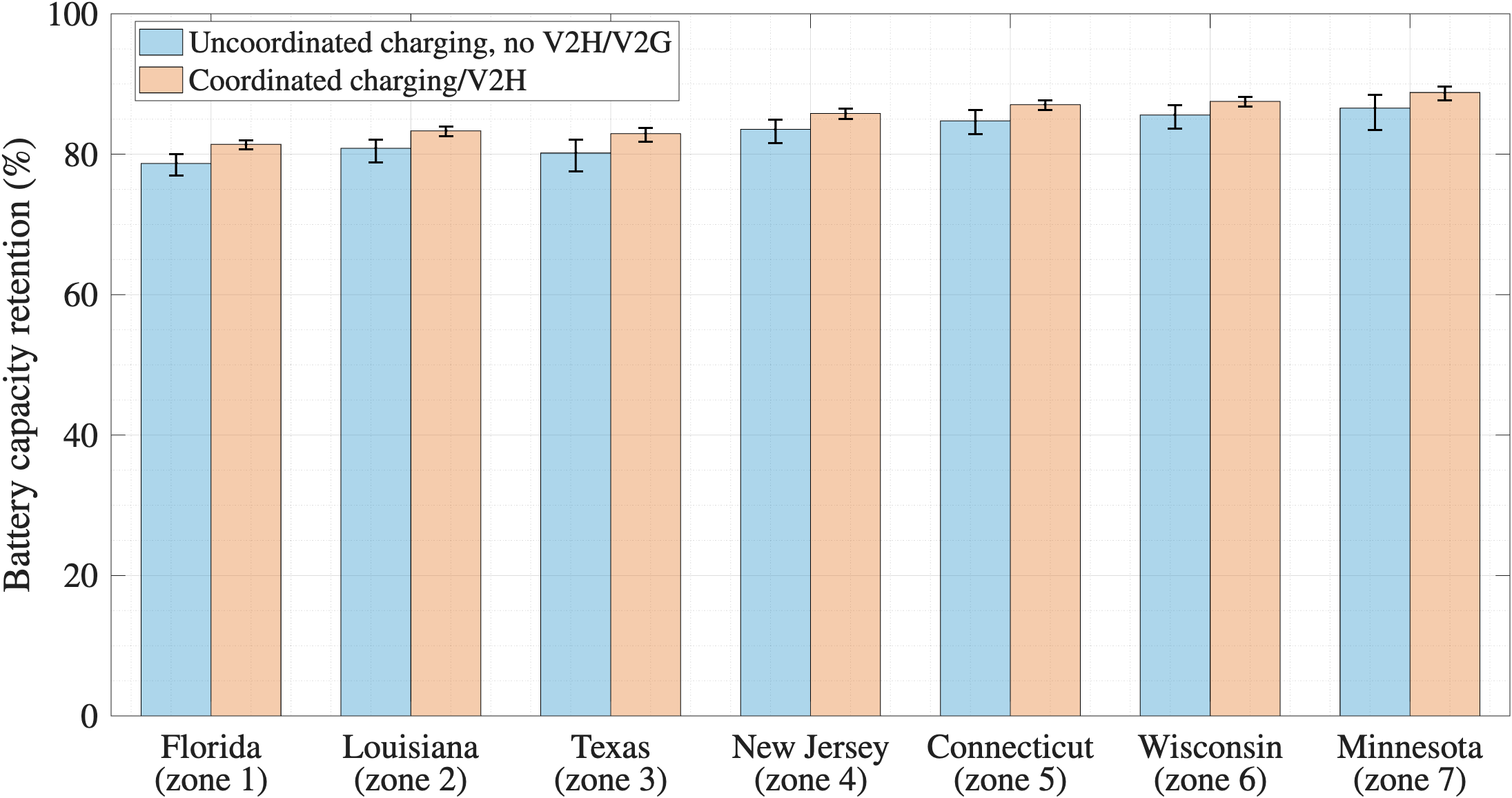}
    \caption{Percent battery energy capacity retention over 20 years with no EV coordination (\replaced{blue}{orange}) and with coordinated V2H (\replaced{orange}{blue}). Columns: Hottest (left) to coldest (right) climates. Estimates are computed by the Battery Lifetime Analysis and Simulation Tool--Lite \cite{smith2023blast}. Error bars indicate the 2.5th to 97.5th percentile range (over vehicles) of battery capacity retention. The uncertainty arises from variation in driving schedule, driving distance, charging behavior, and weather.}
    \label{fig:battery}
\end{figure}

Figure \ref{fig:battery} shows the mean (over vehicles) percent retention of the battery's energy capacity after 20 years in each climate zone. Regardless of the EV charging configuration, batteries lose more energy capacity in warmer climates, as charging at high temperatures accelerates battery degradation. In all climate zones, batteries retain more energy capacity with coordinated charging and V2H than with uncoordinated one-way charging. This is likely because batteries spend less time at high states of charge with coordinated V2H than with uncoordinated one-way charging. The nationwide population-weighted average fraction of battery energy capacity remaining after 20 years is 82\% with uncoordinated charging and 84\% with coordinated V2H.

This paper's focus on peak shaving to reduce grid reinforcement requirements leads to V2H being needed on a small number of days per year, mainly during heatwaves and cold snaps. However, EVs with V2H capabilities can provide a range of services to power grids beyond peak shaving, such as frequency regulation, voltage support, spinning reserve, and arbitraging time-varying energy prices or pollutant intensities. In practice, a V2H-capable EV might provide a mix of these services, \added{potentially leading to substantially different behavior from the peak-shaving strategy considered in this paper. In the example in SI Figure S25, switching from the central optimization strategy in this paper to an energy price arbitrage strategy mildly accelerates battery degradation, reducing mean battery capacity retention after 20 years by 2.57 percentage points, from 88.58\% to 86.01\%.}

\section*{Discussion}\label{sec4}

The modeling in this paper suggests that coordinated V2H could reduce the nationwide distribution grid reinforcement required to support full electrification of residential buildings, commercial buildings, and private vehicles by 53\%. While this modeling assumed 100\% V2H adoption, SI section 5.2 suggests that the same 53\% reduction is achievable with 50\% V2H adoption (population-weighted average over all counties), with higher V2H adoption rates in colder regions and lower rates in hotter regions. The associated savings in utilities' nationwide distribution grid reinforcement costs are \$230 to \$525 billion, or \$2,100 to \$4,900 per V2H-capable EV. These distribution-grid benefits are lower than the typical costs of procuring and installing V2H equipment, which can be \$10,000 or more \cite{Kinstedt2024V2X}, but those costs should decrease as V2H technologies and markets mature. V2H can also provide benefits beyond distribution grids, such as running critical loads during power outages and reducing strain on electricity generation and transmission infrastructure. \added{SI section 5.9 compares V2H costs and benefits in more detail.}

One-way EV coordination without V2H delivers comparatively small reductions in distribution grid reinforcement requirements (\replaced{11.2\%}{11.7\%} nationwide). Where one-way EV coordination can only shift EV load away from peaks, V2H can also power space heating and cooling during cold snaps and heatwaves, the main drivers of annual peaks. Relative to V2H, V2G---which enables an EV to export energy beyond the building to the wider power grid, but entails more technical and regulatory challenges---provides little additional peak shaving. While V2G loosens discharging power constraints, these constraints rarely bind in practice. Capacity constraints on stored energy, rather than instantaneous power, are typically the factor limiting sustained demand reductions over multi-day peak events such as cold snaps and heatwaves. \added{As SI Figure \replaced{S23}{S20} shows, doubling EV battery energy capacities increases V2H's nationwide distribution grid cost reduction potential from 53\% to 75\%.}


Mitigating distribution grid reinforcement only requires using V2H on a small number of days per year in most regions. This result suggests that coordinated V2H could mitigate distribution grid reinforcement with little inconvenience to drivers in most of the United States. During cold snaps in the coldest regions, however, drivers would need to charge during the day---at home, at work, or at roadside stations---to enable overnight V2H. The V2H usage results, in combination with the Battery Lifetime Analysis and Simulation Tool \cite{smith2023blast}, also suggest that coordinated V2H leads to slightly less battery degradation than uncoordinated, one-way EV charging.

Setting up V2H in multifamily buildings can be complicated due to shared electrical infrastructure, more complex metering and billing than single-family housing, and parking limitations. In a sensitivity study with no V2H in multifamily buildings (SI section 5.1), coordinated V2H reduces nationwide distribution grid reinforcement costs by 51\%, compared to 53\% in the central modeling case that allows multifamily V2H. This result suggests that in most regions, policies that accelerate V2H adoption in single-family housing will yield higher benefits to distribution grids than policies focusing on V2H in multifamily buildings. However, neglecting multifamily buildings may create equity issues, as it could prevent apartment dwellers from accessing the resilience benefits of V2H.

The modeling in this paper assumes that EVs can charge at home or at work. Workplace charging enables spatial arbitrage: EVs charging at work to bring energy home for V2H, for example to run heat pumps on the coldest nights. Spatial arbitrage shifts EV load from the residential sector to the commercial sector, potentially increasing strain on distribution grids that serve commercial areas. In a sensitivity study with no EV charging infrastructure at commercial buildings (SI section 5.6), the mean nationwide distribution grid reinforcement cost with coordinated V2H increases from \replaced{\$335}{\$328} to \replaced{\$359}{\$352} billion. This \$24 billion difference can be viewed as a societal benefit that workplace charging infrastructure provides by enabling spatial arbitrage.

This paper has several limitations. First, we could not find open data with wide spatial coverage and high spatial resolution on distribution grid topologies, existing component sizes, mixes of overhead vs. underground lines, or component replacement costs. This limited our ability to model utilities' true distribution grid reinforcement strategies and costs. Instead, we multiplied each county's overall distribution grid capacity growth, aggregated over a large number of component-level upgrades, by a county-specific price distribution. \added{This aggregate-level view can conceal feeder- or transformer-level constraints. For example, if a distribution transformer serving one city block is strained by high power flows, V2H discharging on a different block does nothing to alleviate that strain, even if it appears to at the aggregate level.} For this reason, our cost figures should be viewed as high-level, order-of-magnitude estimates, rather than precise predictions. \added{We encourage utility planners to assess the value of V2H in their own network models.} Data limitations also prevented us from analyzing how electrification or EV coordination might impact voltage support or frequency regulation within distribution grids. Adding sub-county spatial structure to the models in this paper could enable investigation of these effects, provided utilities or utility regulators make the relevant data accessible. If data access remains a challenge, future work could evaluate the use of synthetic distribution grid models \cite{krishnan2017smart}.


Second, this paper considered only medium-voltage distribution grids. We did not model the impacts of electrification or EV coordination on generation, high-voltage transmission, or low-voltage circuitry within buildings. Therefore, the \replaced{\$437}{\$430} to \replaced{\$992}{\$980} billion nationwide grid reinforcement cost range reported here significantly underestimates the likely total cost of electricity infrastructure reinforcement in an all-electric future with no EV coordination or other demand-side management. Including generation (1.4 to 2.1 \$/W for utility solar photovoltaics with batteries and for natural gas combined-cycle \cite{NLR2026ATB}), transmission (0.6 to 2.8 \$/W \cite{andrade2017estimation, larson2020net}), and circuitry within buildings (0.2 to 1.3 \$/W \cite{pergantis2025protecting, davis2024sizing}) alongside distribution (0.6 to 1.3 \$/W) could approximately quadruple (SI section 5.8) both the costs of reinforcing electrical infrastructure to accommodate electrification and the benefits of coordinated V2H. Further work is needed to support and refine these preliminary estimates, however.

Third, this paper estimated the cost of distribution grid reinforcement to utilities, which is less than the cost to ratepayers. For example, a nonprofit municipal utility or rural cooperative might finance a project through a 30-year loan at 5\% interest. In this example, \replaced{\$437}{\$430} to \replaced{\$992}{\$980} billion in utility infrastructure spending, including the cost of capital, would require recovering roughly \$1 to \$2 trillion from ratepayers. The value of V2H to ratepayers also roughly doubles in this example. However, most United States utilities are investor-owned, regulated monopolies that finance infrastructure through a mix of debt and equity. That mix varies over space and time, as do interest rates and regulator-approved rates of return on equity. Additionally, while electrification can require costly distribution grid reinforcement, it also increases electrical energy sales, allowing utilities to spread infrastructure costs over more kWh and potentially putting downward pressure on retail prices \cite{wiser2025factors}. Modeling these effects nationwide would enable carrying grid reinforcement cost estimates all the way through to impacts on ratepayers' electricity bills.

Fourth, the V2H optimization in this paper assumed perfect foreknowledge of EV driving patterns and non-EV loads. In practice, an EV coordination system would face uncertainty from imperfect forecasts of these parameters and potentially from other factors. The estimated 53\% reduction in nationwide distribution grid reinforcement cost from coordinated V2H should therefore be interpreted as an upper bound on the achievable cost reduction. In a sensitivity study (SI section 5.7), we developed a model predictive control algorithm that uses imperfect forecasts to repeatedly re-optimize V2H scheduling over a receding horizon. The algorithm attains \added{80\% to }90\% of the perfect-foresight cost reduction. This is broadly consistent with related studies, which have developed practical EV coordination algorithms that attain 65\% \cite{ghotge2020optimized}, 83\% \cite{pla2024leveraging}, and 90\% \cite{perez2023home} of the performance benefits achievable with perfect forecasts.

There are many other opportunities to extend this work. This paper considered the residential and commercial sectors and private vehicles; the scope could be expanded to include the industrial sector and other forms of transportation. EV coordination could be considered alongside other demand-side management options, such as solar photovoltaics, stationary batteries, thermal energy storage, smart thermostats, more efficient heat pumps and EVs, insulating or air-sealing buildings, or shifting trips from private vehicles to active or public transit. The peak-shaving optimization problems solved in this paper could be reformulated to incorporate other objectives, such air pollution, greenhouse gas emissions, and the costs of generation, transmission, and building-level electrical work. This paper's grid-reinforcement cost estimates could be combined with demographic information to evaluate equity issues, such as cost burdens for disadvantaged communities. Barriers to V2H adoption---such as scarcity of V2H-capable vehicles, outdated regulatory requirements, and consumer unfamiliarity with V2H technology---could be characterized and strategies to lower these barriers could be evaluated. Dynamic modeling could investigate how the sequencing of electrification vs. V2H installation affects grid reinforcement requirements. Ultimately, all of the above could be combined to enable recommendation of location-specific mixes of grid upgrades and demand-side management measures that appropriately balance the many different costs and benefits to stakeholders.

\section*{Methods}\label{sec:method}

\subsection*{Data}

We develop a new version of the EDGIE toolbox \cite{priyadarshan2024edgie, Priyadarshan2025} to simulate housing and EVs. EDGIE accounts for spatial variation in weather and the building and vehicle stocks. It uses ResStock data \cite{reyna2022us,NREL2024BuildingTypology} on building types, floor areas, and business-as-usual appliances, but custom, experimentally-validated models of building thermal dynamics. EDGIE uses historical American Society of Heating, Refrigerating and Air Conditioning Engineers standards to calibrate building insulation and infiltration levels \cite{ashrae_90_2_2001_addendum}. We fit heat pump coefficient-of-performance curves to manufacturer data aggregated by the Northeast Energy Efficiency Partnerships \cite{NEEP2023ASHP}. We tune indoor temperature setpoints to Residential Energy Consumption Survey data \cite{EIA2020RECS}. We obtain domestic hot water draws from Building America analysis spreadsheets \cite{hpwh}. EDGIE uses the Multifamily Residential Electricity Dataset \cite{meinrenken2020mfred} for miscellaneous electrical loads (everything other than space heating, air conditioning, water heating, and EV charging). We obtain design heating and cooling outdoor temperatures from Track B of \cite{EnergyStar}.  We obtain the number of vehicles per household in each county from the United States census survey \cite{USCensus_DataCensus}. We classify EVs as small (e.g., coupes and sedans) or large (e.g., pickup trucks and sport utility vehicles). Small EVs have lower battery capacities (50 to 90 kWh) than large EVs (120 to 170 kWh) \cite{EVDatabase2026}. Small EVs also have lower energy intensities (energy used per unit distance driven). Energy intensities increase in cold and hot weather, mainly due to cabin heating and cooling \cite{seo2025effects}. We model these effects according to \cite{yuksel2015effects}. We also validate the driving distances with the National Household Travel Survey (discussed in SI section 4).

The Methods section of \cite{Priyadarshan2025} summarizes most datasets we use with EDGIE in this paper. This paper updates several datasets and adds two-way EV coordination to EDGIE. We use ComStock data \cite{NREL_ComStock_Datasets} on weather and commercial load profiles for each county under business as usual (scenario 0) and in an all-electric future (scenario 55). The residential sector uses physics-based thermal models to generate county-specific load profiles, while the commercial sector uses externally sourced, pre-computed profiles rescaled to match aggregate energy data (discussed in SI section 1). EVs can charge at home or at work. In V2H and V2G scenarios, EVs can discharge at home but not at work. Based on National Household Travel Survey 2017 data, we select a random 30\% of vehicles to stay home on any given day \cite{chen2025vehicle}. We use the Census Survey \cite{USCensus_DataCensus} and obtain commute time to model commute distance. SI section 4 discusses modeling of driving patterns in more detail.

\subsection*{EV coordination summary}

EDGIE uses linear ordinary differential equations to model space heating, air conditioning, water heating, and EVs. The authors' previous work \cite{Priyadarshan2025} discusses EDGIE's models, input parameters, and empirical validation. SI section 1 provides more background on the modeling approach. This section summarizes the optimization methods used in this paper; the next section provides the full mathematical details.

We use deterministic optimization with perfect forecasts of future driving behavior and non-EV demand to simulate optimal one-way EV coordination, V2H, and V2G. All optimization problems are convex and solved to global optimality. In each county, we optimize for seven days at one-hour time steps for 100 location-specific housing units and the corresponding numbers of private vehicles and commercial buildings, then rescale the resulting power profiles according to the county's population. In a sensitivity study (discussed in SI section 2.4), we found that the residential and commercial percent grid reinforcement requirement reductions---our key performance indicators---with 100 housing units closely matched the corresponding results for 1,000 housing units. This trend was robust to variation in climates and the building and vehicle stocks. We therefore selected 100 housing units for optimization, rather than 1,000, to reduce computation time.

The EV coordination objective is to minimize a weighted sum of the excess peak (over time) aggregate (over vehicles and buildings) residential power demand above today's residential distribution grid capacity, the excess peak aggregate commercial power demand above today's commercial distribution grid capacity, the cumulative (over time) aggregate energy use, an aggregate one-norm penalty on switches between EV charging modes, and the aggregate deficit between the final energy stored in each EV battery and the initial energy. Where possible, we set the weights on terms in the objective function based on real data. We use location-specific residential and commercial retail electricity prices from Electric Power Monthly data \cite{EIA_2026_ElectricPowerMonthly_Table5_6A}. We use the energy price divided by the charging efficiency to penalize deficits between final and initial stored energies. We use the mean distribution grid reinforcement price to penalize demand peaks in excess of today's grid capacities. We tune the weight on the EV mode-switching penalty through Pareto analysis, as discussed in SI section 2.2.

Constraints include EV driving patterns, battery dynamics, energy capacities, and power capacities. EVs can charge at home or at work. For one-way EV coordination, EVs cannot discharge except while driving. For V2H, we assign each EV to a particular house or multifamily building according to location-specific vehicle ownership patterns; EV discharge powers at home cannot exceed their buildings' power demands. For V2G, discharge powers at home are constrained only by charging station capacities, allowing EVs to export power beyond the building to the distribution grid. Battery dynamics are modeled using linear ordinary differential equations. Each battery's stored energy is constrained above at the battery's energy capacity and below at 20\% of the energy capacity. Unless stated otherwise, all the random variables mentioned in this document are drawn from independent symmetric triangular distributions over the specified ranges.

\subsection*{EV optimization details}

This section presents the mathematical details of how we formulate the one- and two-way EV coordination problems in an optimization framework. We begin with the decision variables, objective function, and constraints. Throughout this section, we index discrete time steps by the integer $k = 0$, \dots, $K$, housing units by $h = 1$, \dots, $H$, buildings by $b = 1$, \dots, $B$, and vehicles by $v = 1$, \dots, $V$.

\subsubsection*{Parameters}\label{Parameters}

The price parameters include the residential retail electricity price $\pi_r$ (\$/kWh), the commercial retail electricity price $\pi_c$ (\$/kWh), the distribution grid reinforcement price $\pi_g$ (\$/kW), and the EV power nonsmoothness penalty weight $\pi_n$ (\$/kW). The objective function also uses today's residential grid capacity $G_r$ (kW), today's commercial grid capacity $G_c$ (kW), and the future distribution grid headroom $\phi$ (-).

The EV battery parameters include the minimum chemical energy $\underline{e}_v$ (kWh), the maximum chemical energy $\overline{e}_v$ (kWh), the initial chemical energy $e_{v0}$ (kWh), the discrete-time dynamics parameter $a_{2v}$ (-), the battery self-dissipation rate $r_v$ (h$^{-1}$), the charging efficiency $\eta_{cv}$ (-), the discharging efficiency $\eta_{dv}$ (-), the charging power capacity $\overline{p}_{cv}$ (kW), the discharging power capacity $\overline{p}_{dv}$ (kW), and the chemical power discharged for driving $w_{2v}(k)$ (kW). The time step duration is $\Delta t$ (h).

The allocation parameters include the vehicle-to-housing-unit allocation indicator $A_{hv}$ (-), the housing-unit-to-building allocation indicator $C_{bh}$ (-), the vehicle-to-building allocation indicator $D_{bv}$ (-), the vehicle-at-home indicator $I_{rv}(k)$ (-), and the vehicle-at-work indicator $I_{cv}(k)$ (-).

The load parameters include the residential space heating and cooling electric power $p_{1h}(k)$ (kW), the residential water heating electric power $p_{3h}(k)$ (kW), the residential miscellaneous electric load, $p_{mh}(k)$ (kW), and the aggregate non-EV commercial electric power $P_c(k)$ (kW).

\subsubsection*{Variables}\label{Variables}
The EV optimization variables are the stored chemical potential energies
\[ \{ e_v(k) \mid v = 1, \ldots, V,\; k = 0, \ldots, K \}, \]
the chemical charging (or if negative, discharging) powers
\[ \{ u_{2v}(k) \mid v = 1, \dots, V, \ k = 0, \dots, K - 1 \}, \]
the electric charging (or discharging) powers 
\[ \{ p_{2v}(k) \mid v = 1, \ldots, V,\; k = 0, \ldots, K-1 \}, \]
the aggregate residential electric powers
\[\{ R(k) \mid k = 0, \dots, K - 1 \} , \]
and the aggregate commercial electric powers 
\[\{ C(k) \mid k = 0, \dots, K - 1\}.\]
In total, there are $(3K + 1)V + 2K$ variables.

The aggregate residential power at time $k$ is defined as
\begin{equation}
R(k) = \sum_{h=1}^{H} p_{1h}(k) + \sum_{v=1}^{V} I_{rv}(k) p_{2v}(k) + \sum_{h=1}^{H} p_{3h}(k) + \sum_{h=1}^{H} p_{mh}(k) .
\label{eq:residentialload}
\end{equation}
Here, $p_{1h}$, $p_{2v}$, and $p_{3h}$ are the heat pump electric power for housing unit $h$, the EV electric power for vehicle $v$, and the water heater electric power for housing unit $h$, respectively. The miscellaneous electrical load $p_{mh}$ for housing unit $h$ includes lights, electronics, kitchen appliances, and so on. The indicator variable $I_{rv}$ is defined as
\begin{equation}
I_{rv}(k) = \begin{cases}
1 &\text{if vehicle $v$ is plugged in to a residential building at time $k$} \\
0 &\text{otherwise.}
\end{cases}
\end{equation}
Similarly, the aggregate commercial power $C$ at time $k$ is
\begin{equation}
C(k) = P_c(k) + \sum_{v=1}^{V} I_{cv}(k) p_{2v}(k) , \label{eq:commercialload}
\end{equation}
where $P_c$ is the rescaled aggregate commercial load from the ComStock dataset \cite{NREL_ComStock_Datasets} (discussed in SI section 1.5 ). The indicator variable $I_{cv}$ is defined as
\begin{equation}
I_{cv}(k) = \begin{cases}
1 &\text{if vehicle $v$ is plugged in to a commercial building at time $k$} \\
0 &\text{otherwise.}
\end{cases}
\end{equation}

\subsubsection*{Objective function}\label{Objectives}

Our goal is to minimize
\begin{equation}
\begin{aligned}
    & \frac{\pi_r }{K} \underbrace{\Delta t\sum_{k=0}^{K-1} R(k)}_{\text{residential energy}} + \frac{\pi_c }{K} \underbrace{\Delta t \sum_{k=0}^{K-1} C(k)}_{\text{commercial energy}} + \pi_r \underbrace{\sum_{v=1}^{V} \frac{ \max\left(0, e_v(0) - e_v(K)\right) }{ \eta_{cv} } }_{\text{EV battery energy deficit}} \\
    & + \pi_g \bigg[ \underbrace{\max\left(0, \phi  \max(R(0), \dots, R(K-1)) - G_r \right)}_{\text{residential distribution grid reinforcement}} 
    \\
    &+  \underbrace{ \max\left(0, \phi  \max (C(0), \dots, C(K-1)) - G_c \right)}_{\text{commercial distribution grid reinforcement}} \bigg] \\
  & + \frac{\pi_n}{K - 1} \underbrace{\Delta t \sum_{k=0}^{K-2} \sum_{v=1}^V \left| p_{2v}(k+1) - p_{2v}(k) \right|}_{\text{EV power nonsmoothness}} .
    \label{eq:objective}
\end{aligned}
\end{equation}

The first two terms in the objective function \eqref{eq:objective} are the electrical energy used in the residential and commercial sectors over the planning horizon. They are penalized at the residential and commercial energy prices, $\pi_r$ and $\pi_c$, respectively. The third term penalizes depletion of the energy stored in each battery relative to its initial energy. Without this penalty, the optimization tends to leave EV batteries nearly empty at the end of the planning horizon. For vehicle $v$, the deficit (if any) between the final and initial stored energies is penalized at price $\pi_r / \eta_{cv}$, which models the assumption that the deficit will be made up for by recharging at the residential energy price $\pi_r$ and efficiency $\eta_{cv}$. The fourth and fifth terms are the distribution grid reinforcement requirements in the residential and commercial sectors. These terms are both penalized at the distribution grid reinforcement price $\pi_g$. The sixth term in \eqref{eq:objective} is a one-norm penalty that tends to smooth out the EV power profiles. This penalty discourages solutions that, for example, rapidly switch an EV between charging and discharging, potentially straining relays or mechanical components in home charging stations. The sixth term also limits user inconvenience by reducing the overall use of V2H. Reducing rapid switching and excessive cycling can also avoid battery degradation. For larger nonsmoothness penalty weights $\pi_n$, the optimization will generally yield solutions with $p_{2v}(k+1) = p_{2v}(k)$ for more vehicles $v$ and times $k$. SI section 2.2 discusses how we tune $\pi_n$ and shows that EV power profiles can be smoothed significantly with essentially no loss of peak-shaving performance (SI Figure S1). The formulation above does not include battery degradation directly in the objective, but future work could modify this.

The residential energy, commercial energy, and EV power nonsmoothness terms in \eqref{eq:objective} grow approximately linearly with the time horizon $K$, while the other terms are approximately independent of $K$. To enable optimization over flexible time horizons without retuning the nonsmoothness penalty weight $\pi_n$, we therefore scale the residential energy, commercial energy, and EV power nonsmoothness by a factor of $1/K$.

\subsection*{Constraints}\label{Constraints}

The stored chemical potential energy $e_v$ and chemical charging (or if negative, discharging) power $u_{2v}$ must satisfy the discrete-time dynamics
\begin{equation}
    e_v(k+1) = a_{2v} e_v(k) + \frac{1 - a_{2v}}{r_v}(u_{2v}(k) - w_{2v}(k)), \ v = 1, \dots, V, \ k = 0, \dots, K-1 , \label{batteryDynamics}
\end{equation}
with $a_{2v} = \exp(-r_v \Delta t)$. The initial energy must satisfy
\begin{equation}
    e_v(0) = e_{v0} , \ v = 1, \dots, V .
\end{equation}
The energy capacity constraints
\begin{equation}
   \underline{e}_v \leq e_v(k) \leq \bar{e}_v , \ v = 1, \dots, V, \ k = 1, \dots, K 
\end{equation}
must also hold. The electric charging (or discharging) power $p_{2v}$ and chemical charging power $u_{2v}$ are related by the convex, nondecreasing, piecewise linear function
\begin{equation}
p_{2v}(k) = \max \left( \dfrac{u_{2v}(k)}{\eta_{cv}}, \ \eta_{dv} u_{2v}(k) \right) , \ v = 1, \dots, V, \ k = 0, \dots, K - 1 .
\end{equation}

The electric charging power $p_{2v}$ must satisfy the power constraints
\begin{equation}
- I_{rv}(k) \bar{p}_{dv} \leq p_{2v}(k) \leq \bar{p}_{cv} (I_{rv}(k) + I_{cv}(k)) , \ v = 1, \dots, V, \ k = 0, \dots, K - 1 ,
\end{equation}
with $\bar p_{dv} = 0$ if only one-way EV charging is allowed and $\bar p_{dv} > 0$ if V2H or V2G is allowed. Multiplying the discharging power limit $\bar p_{dv}$ by the indicator $I_{rv}(k)$ that vehicle $v$ is plugged in to a residential building at time $k$ prevents discharging at commercial buildings. Similarly, multiplying the charging power limit $\bar p_{cv}$ by $I_{rv}(k) + I_{cv}(k)$ prevents charging when vehicle $v$ is not plugged in to a residential or commercial building. Because an EV can't be simultaneously plugged in to a residential building and a commercial building, $I_{rv}(k) + I_{cv}(k) \in \{0, 1\}$ for all $v$ and $k$. While the constraints enforce load balance for building energy demand, V2H operation introduces additional energy consumption due to non-ideal battery charging and discharging efficiencies. We therefore include aggregate energy use in the objective function to account for and limit these efficiency losses.

The remaining constraints involve assignment of vehicles to buildings for V2H optimization. We let  $D_{bv} \in \{0,1\}$ indicate whether vehicle $v$ is assigned to building $b$,  $C_{bh} \in \{0,1\}$ indicate whether housing unit $h$ is assigned to building $b$ (this is necessary to model V2H in attached multifamily housing), and $A_{hv} \in \{0,1\}$ indicate whether vehicle $v$ is assigned to housing unit $h$. We consider three V2H configurations for attached multifamily buildings (SI section 5.1): An optimistic scenario in which the total V2H discharge from all the building's vehicles cannot exceed the whole-building load, a middle-of-the-road scenario in which each housing unit's V2H discharge cannot exceed that housing unit's load, and a pessimistic scenario in which V2H is not allowed in multifamily buildings.

In the optimistic scenario, the V2H constraint is
\begin{equation}
    -\sum_{v=1}^V D_{bv} I_{rv}(k) p_{2v}(k) \leq C_{bh}(p_{1h}(k) + p_{3h}(k) + p_{mh}(k)) \text{ for all $b$ and $k$}.
\end{equation}
In words, the total discharge power of all EVs in building $b$ must not exceed the total non-EV load of all housing units in that building. This model implicitly assumes that each EV has its own charger. In multifamily buildings, this constraint admits the possibility of vehicle-to-vehicle energy transfer, where one EV charges while another discharges, as long as the net building-level discharge does not exceed the total building load. A mixed-integer programming formulation could prevent this scenario at the cost of increased computation time.
We use the continuous  formulation and accept that Scenario 1 is the most optimistic, as it permits unconventional energy transfers within a multifamily building.

In the middle-of-the-road scenario, the V2H constraint is
\begin{equation}
    -\sum_{v=1}^V A_{hv} I_{rv}(k) p_{2v}(k) \leq p_{1h}(k) + p_{3h}(k) + p_{mh}(k)  \text{ for all $h$ and $k$}.
\end{equation} 
The middle-of-the-road scenario constrains V2H discharging at each individual housing unit: The net discharge from all EVs assigned to the housing unit cannot exceed that housing unit's load.

In the pessimistic scenario, the V2H constraint is
\begin{equation}
\begin{aligned}
    -\sum_{v=1}^{V} A_{hv} I_{rv}(k) p_{2v}(k) &\leq p_{1h}(k) + p_{3h}(k) + p_{mh}(k) 
    \text{ for all $h \in \mathcal{H}_\text{det}$ and $k$ } \\
    p_{2v}(k) &\geq 0 \text{ for all $v \in \mathcal{V}_\text{att}$ and $k$.}
\end{aligned}
\end{equation} 
In the pessimistic scenario, V2H is only permitted for housing units with $h \in \mathcal{H}_\text{det}$, the set of detached houses. The total discharge from all vehicles assigned to each detached house cannot exceed that house's load. V2H is not allowed for vehicles with $v \in \mathcal{V}_\text{att}$, the set of vehicles assigned to housing units in attached multifamily buildings. For V2G, all V2H constraints are removed. When plugged in to a residential building, any vehicle can export power beyond the building to the broader distribution grid.

\backmatter

\bmhead{Supplementary information} The online version contains supplementary material.

\bmhead{Acknowledgements} The authors thank Kyri Baker, Constance Crozier, and Levi Premer for helpful discussion. This paper builds upon earlier work funded by the Center for High Performance Buildings at Purdue University, grant CHPB-60-2024. The authors also thank the Ray W. Herrick Laboratories for financial support through the William Uffman Fellowship. We thank the School of Mechanical Engineering at Purdue University for support through the Perry Graduate Fellowship and the Bilsland Fellowship.

\section*{Declarations}

\begin{itemize}

\item Competing interests: The authors declare no competing interests.
\item Data and code availability: The data and code that support this paper are available at https://github.com/priyada7/EDGIE 
\item Author contributions: Conceptualization: P.P. and K.J.K. Data curation: P.P. Formal analysis: P.P. and K.J.K. Funding acquisition: K.J.K. Investigation: P.P. and K.J.K. Methodology:
P.P. and K.J.K. Project administration: K.J.K.
Resources: K.J.K. Software: P.P. Supervision: K.J.K. Validation: P.P. and K.J.K. Visualization: P.P. Writing -- original draft: P.P. Writing -- review and editing: P.P. and K.J.K.
\end{itemize}


\noindent

\bibliography{sn-bibliography}

\end{document}